\documentclass[aip,jcp,reprint,superscriptaddress]{revtex4-2}

\usepackage{amsmath}
\usepackage{amssymb}
\usepackage{bm}
\usepackage{graphicx}
\usepackage{tikz}
\usepackage{url}

\newcommand{\Liouvillian}{\mathcal{L}}
\newcommand{\Diss}{\mathcal{D}}

\begin{document}

\title{A linewidth sum rule reveals hidden noise correlations in molecular aggregates}

\author{Eric R. Bittner}
\email{ebittner@central.uh.edu}
\affiliation{Department of Physics, University of Houston, Houston, Texas 77204, USA}
\affiliation{Institut Courtois \& D\'epartement de physique, Universit\'e de Montr\'eal, Montr\'eal, Qu\'ebec H2V~0B3, Canada}

\author{Carlos Silva-Acu\~na}
\email{carlos.silva@umontreal.ca}
\affiliation{Institut Courtois \& D\'epartement de physique, Universit\'e de Montr\'eal, Montr\'eal, Qu\'ebec H2V~0B3, Canada}
\affiliation{School of Chemistry and Biochemistry, Georgia Institute of Technology, Atlanta, Georgia 30332, USA}

\begin{abstract}
Correlated fluctuations of a shared environment can protect electronic
coherence, synchronize coupled emitters, and leave them entangled, yet linear
absorption is blind to them. We show that the homogeneous linewidths of
coupled chromophores obey an exact sum rule: the double-quantum linewidth
minus the sum of the single-quantum linewidths equals the cross-covariance
of the site-energy noise less the mean transfer rate. Site energies,
electronic coupling, biexciton shift, and population relaxation all cancel.
The rule rests on one structural fact: coherences with the ground state
evolve under a non-Hermitian effective Hamiltonian that conserves excitation
number. It extends to aggregates of any size, to fluctuating couplings, and,
through Bloch--Redfield theory, to baths with memory. A double-quantum line
broader than the two single-quantum lines together certifies positively
correlated noise without a transfer rate or an exciton model, and the same
widths fix the otherwise hidden zero-quantum dephasing rate. In H and J
dimers, packing leaves the widths unchanged but sets how precisely noisy
spectra reveal the correlation. Unlike differential multiple-quantum
relaxation in NMR, the rule needs no zero-quantum coherence and holds at any
electronic coupling.
\end{abstract}

\maketitle

\section{Introduction}
\label{sec:intro}

Electronic excitations in molecular aggregates move through a fluctuating
environment. When neighboring chromophores respond to the same nuclear
coordinates, the fluctuations of their transition energies become
correlated, positively or negatively. Theory predicts that such correlations
protect excitonic
coherence~\cite{AbramaviciusMukamel2011Correlated,Bittner2024PhilMag},
synchronize coupled emitters~\cite{Tyagi2024Huygens,Bittner2025Sync}, and can
leave them entangled~\cite{Tyagi2024Huygens,TyagiBittnerBassler2026}. Each of
these effects rests on a quantity that has proved hard to measure.

Whether real environments are correlated has been argued for two decades.
Long-lived beats in two-dimensional spectra of the Fenna--Matthews--Olson
(FMO) complex and a bacterial reaction center were first explained by
strongly correlated site-energy
fluctuations~\cite{Engel2007,Lee2007,Panitchayangkoon2010}. Molecular
dynamics then found no significant spatial correlation in the LH2
antenna~\cite{OlbrichKleinekathofer2010} or in FMO~\cite{Olbrich2011}, and
the beats were largely reassigned to vibrational and vibronic
coherence~\cite{Christensson2012,Tiwari2013,Chin2013}; electronic coherence
in FMO decays within a few hundred
femtoseconds~\cite{Duan2017,Thyrhaug2018,Cao2020}. Yet FMO excitons still
show synchronized spectral motion~\cite{Rolczynski2018}, and the B800 and
B850 rings of LH2 share coherence and initial
excitation~\cite{HarelEngel2012,Karki2019BeforeForster}. Correlation in the
exciton basis does not settle the question, because delocalization
correlates exciton energies even when each pigment has its own
bath~\cite{CaycedoSoler2018}. Part of the difficulty is fundamental: in the
white-noise limit, linear absorption carries no information about the
site-basis correlation, and nonlinear signals mix it with vibronic
structure, disorder, and excitonic mixing.

NMR offers an analogy. When the chemical shifts of two nuclei fluctuate
together, their double-quantum coherence dephases faster than their
zero-quantum coherence, and the difference isolates the correlated
part~\cite{KloiberKonrat2000,Lundstrom2005}. That analysis compares two
coherences of weakly coupled spins. Neither condition holds in optics: in a
coupled aggregate the zero-quantum coherence mixes with populations, and the
electronic coupling is often comparable to the site-energy differences.
Electronic double-quantum coherence (DQC) spectroscopy already resolves
two-exciton
structure~\cite{Kim2009DQC,Nemeth2010,Turner2011,Karki2019BeforeForster}.
That the double-quantum coherence dephases at a rate set by
$\delta\epsilon_1+\delta\epsilon_2$ follows from Kubo's line-shape
theory~\cite{Kubo_1962}; the obstacle is that coupling, relaxation, and
transfer broaden every line as well.

Here we show that the DQC linewidth and the two single-quantum linewidths
give the cross-covariance of the site-energy noise through a sum rule that
is exact at any coupling, cancels population relaxation, isolates energy
transfer, and extends to aggregates of any size, without a model of the
exciton Hamiltonian. Section~\ref{sec:model} defines the model and the DQC
signal. Section~\ref{sec:sumrule} derives the rule and tests it.
Section~\ref{sec:general} extends it to $N$ sites, to fluctuating couplings,
and to baths with memory. Section~\ref{sec:HJ} compares H and J dimers, and
Sec.~\ref{sec:kbar} shows how to obtain the transfer rate from pump--probe
kinetics. Section~\ref{sec:measured} discusses measured lines, and
Sec.~\ref{sec:implications} the consequences: violations as diagnostics, a
correlation witness, the hidden zero-quantum rate, collective protection,
and qubits. A companion
paper recovers the model parameters, $\xi$ among them, by fitting complete
complex spectra with a derivative-guided method~\cite{BittnerSilvaSAKEDT2026}
(Sec.~\ref{sec:sumrule}).

\section{Model and double-quantum signal}
\label{sec:model}

\subsection{Correlated-noise dimer}

We consider two coupled chromophores in the $su(2)\otimes su(2)$ site basis
$\{|00\rangle,|10\rangle,|01\rangle,|11\rangle\}$ with the Hamiltonian
\begin{align}
H={}&\epsilon_1|10\rangle\langle10|+\epsilon_2|01\rangle\langle01|
+(\epsilon_1+\epsilon_2+\Delta_{\rm B})|11\rangle\langle11|\nonumber\\
&+J_{12}\left(|10\rangle\langle01|+|01\rangle\langle10|\right),
\label{eq:H}
\end{align}
where $\epsilon_i$ are the site transition energies and $\Delta_{\rm B}$
is the biexciton shift. Throughout, we use reduced  units setting, $\hbar=1$ and $\epsilon_1=1$: 
energies, widths, and rates are in units of $\epsilon_1$, and times in units
of $\hbar/\epsilon_1$. For 
comparison to electronic dimer systems probed by optical excitations with 
$\epsilon_1=2$~eV,  the time-unit corresponds to $\hbar/\epsilon_1$ to $\approx$0.33~fs. 
All line-widths are taken as
half-widths at half maximum.

\begin{figure*}[t]
\centering
\begin{minipage}[c]{0.40\textwidth}
\centering
\textbf{(a)}\par\smallskip
\begin{tikzpicture}[x=1cm,y=1cm,font=\small]
\foreach \x/\i in {-1.42/1,1.42/2} {
  \draw[rounded corners=3pt,draw=black!55,fill=black!3]
    (\x-0.65,0) rectangle (\x+0.65,0.95);
  \draw[semithick] (\x-0.29,0.29) -- (\x+0.29,0.29);
  \draw[semithick] (\x-0.29,0.59) -- (\x+0.29,0.59);
  \node[above=2pt] at (\x,0.95) {Site \i};
  \draw[blue!65!black,semithick] (\x,0) -- (\x,-0.10)
    -- ++(-0.10,-0.09) -- ++(0.20,-0.09) -- ++(-0.20,-0.09)
    -- ++(0.20,-0.09) -- ++(-0.10,-0.09) -- (\x,-0.67);
  \node[draw=blue!65!black,fill=blue!8,rounded corners=3pt,
        minimum width=1.43cm,minimum height=0.55cm] (noise\i)
    at (\x,-0.95) {$\delta\epsilon_\i(t)$};
}
\draw[semithick] (-0.77,0.46) -- node[above] {$J_{12}$} (0.77,0.46);
\draw[blue!65!black,semithick,dashed] (noise1.east) --
  node[below] {$\xi$} (noise2.west);
\end{tikzpicture}
\end{minipage}\hfill
\begin{minipage}[c]{0.56\textwidth}
\centering
\textbf{(b)}\par\smallskip
\resizebox{\linewidth}{!}{%
\begin{tikzpicture}[
  x=1cm,y=1cm,
  state/.style={draw=black!45,rounded corners=2pt,minimum width=1.27cm,
                minimum height=0.62cm,inner sep=2pt,font=\small},
  pulse/.style={->,semithick,draw=black!70},
  interval/.style={font=\scriptsize,align=center}
]
\node[state] (one) at (-2.5,0) {$|e_\pm\rangle\langle g|$};
\node[state,draw=blue!65!black,fill=blue!9,very thick] (two) at (0,0)
  {$|f\rangle\langle g|$};
\node[state] (outa) at (2.48,0.53) {$|e_\pm\rangle\langle g|$};
\node[state] (outb) at (2.48,-0.53) {$|f\rangle\langle e_\pm|$};
\node[interval,above=3pt] at (one.north) {$t_1$\\single quantum};
\node[interval,above=3pt,text=blue!65!black] at (two.north)
  {$t_2$\\double quantum};
\node[interval,above=3pt] at (outa.north) {$t_3$\\single quantum};
\draw[pulse] (one.east) -- node[above,font=\scriptsize] {pulse 2} (two.west);
\draw[pulse] (two.east) -- node[pos=0.72,above,font=\scriptsize] {$+$} (outa.west);
\draw[pulse] (two.east) -- node[pos=0.72,below,font=\scriptsize] {$-$} (outb.west);
\node[font=\scriptsize,fill=white,inner sep=1pt] at (1.22,0) {pulse 3};
\node[interval,below=5pt,text=blue!65!black] at (two.south)
  {$\delta\epsilon_1+\delta\epsilon_2$\\
   dephasing rate $\gamma(1+\xi)$};
\end{tikzpicture}}
\end{minipage}
\par\medskip
\includegraphics[width=\textwidth]{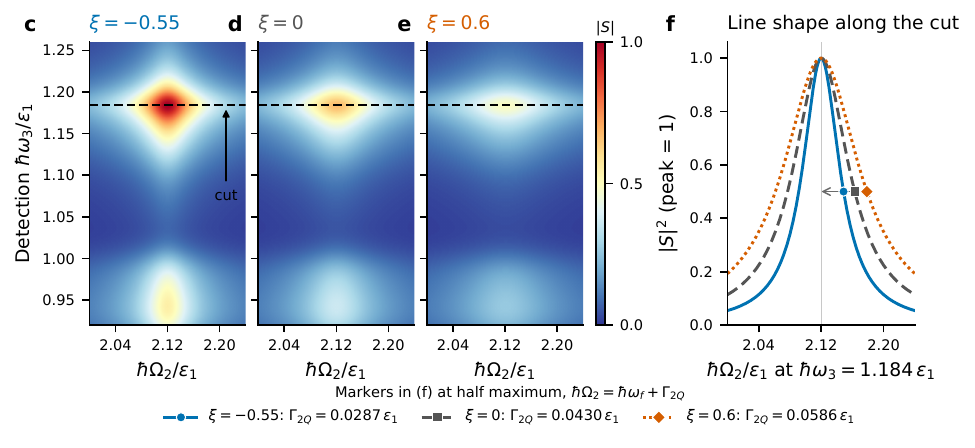}
\caption{(a) Two chromophores with coupling $J_{12}$ and site-energy
fluctuations correlated by $\xi$. (b) Coherences in the
$+\mathbf k_1+\mathbf k_2-\mathbf k_3$ DQC signal. During $t_2$ the
coherence $|f\rangle\langle g|$ samples $\delta\epsilon_1+\delta\epsilon_2$
and, for equal noise strengths, dephases at $\gamma(1+\xi)$. The two
emitting pathways enter with opposite signs and interfere. (c--e) DQC
magnitude, Eq.~\eqref{eq:dqc}, of the benchmark H dimer of
Sec.~\ref{sec:HJ} at $\omega_1=1.09$ for three values of
$\xi$, on a common scale. (f) $|S_{\rm DQC}|^2$ along $\Omega_2$ at the
upper-exciton row $\omega_3=1.184$ (dashed in c--e). Every such cut is the
Lorentzian of Eq.~\eqref{eq:dqc-pole}, centred at $\omega_f$ with
half-width $\Gamma_{2Q}$ (markers). Model units, $\epsilon_1=1$.}
\label{fig:model}
\end{figure*}

The local site-energy fluctuations $\delta\epsilon_i(t)$ couple through the
occupations $n_1=|10\rangle\langle10|+|11\rangle\langle11|$ and
$n_2=|01\rangle\langle01|+|11\rangle\langle11|$. We these to be
classical, stationary, and Gaussian, with correlation functions
$C_{ij}(t)=\langle\delta\epsilon_i(t)\delta\epsilon_j(0)\rangle$. In the
white-noise limit, $C_{ij}(t)=K_{ij}\delta(t)$, and a coherence
$|a\rangle\langle b|$ dephases at
$\tfrac12\Delta\bm n^{\mathsf T}K\Delta\bm n$, where $\Delta\bm n$ is the
difference of the ket and bra site
occupations~\cite{Kubo_1962,Kubo_1969,Mukamel1995}. Adding population
relaxation and incoherent transfer as phenomenological dissipators gives
\begin{align}
\Liouvillian\rho={}&-i[H,\rho]
-\frac12\sum_{i,j}K_{ij}[n_i,[n_j,\rho]]
+\sum_i r_i\,\Diss[s_i]\rho\nonumber\\
&+k_{1\to2}\,\Diss[T_{12}]\rho+k_{2\to1}\,\Diss[T_{21}]\rho,
\label{eq:L}
\end{align}
with $\Diss[C]\rho=C\rho C^\dagger-\tfrac12\{C^\dagger C,\rho\}$. The
operators $s_1=|00\rangle\langle10|+|01\rangle\langle11|$ and
$s_2=|00\rangle\langle01|+|10\rangle\langle11|$ lower each site at rate
$r_i$, including decay out of the biexciton, and
$T_{12}=|01\rangle\langle10|$ and $T_{21}=|10\rangle\langle01|$ transfer an
excitation at rates $k_{1\to2}$ and $k_{2\to1}$. We write
$|g\rangle=|00\rangle$, $|f\rangle=|11\rangle$, and $|e_\pm\rangle$ for the
one-exciton eigenmodes, and $\xi=K_{12}/\sqrt{K_{11}K_{22}}\in[-1,1]$ for
the normalized correlation; for equal noise strengths
$K=\gamma\begin{pmatrix}1&\xi\\ \xi&1\end{pmatrix}$. A shared mode that
shifts both gaps the same way gives $\xi>0$; one that shifts them oppositely
gives $\xi<0$ [Fig.~\ref{fig:model}(a)].

\subsection{The optical absorption spectrum insensitive to $\xi$.}

The two ground--one-exciton coherences have $\Delta\bm n=(1,0)$ and
$(0,1)$, so $K_{12}$ drops out of both and of every combination of them that
$J_{12}$ creates. In the white-noise limit, linear absorption therefore has
an exact null direction along $\xi$. The biexciton--ground coherence
$|11\rangle\langle00|$ has $\Delta\bm n=(1,1)$ and dephases at
$\tfrac12(K_{11}+K_{22})+K_{12}$, or $\gamma(1+\xi)$ for equal noise
strengths: correlation broadens the double-quantum line and anticorrelation
narrows it [Fig.~\ref{fig:model}(b)]. The zero-quantum coherence, with
$\Delta\bm n=(1,-1)$, dephases at
$\tfrac12(K_{11}+K_{22})-K_{12}$~\cite{AbramaviciusMukamel2011Correlated}.
The same selection decides which Bell states survive correlated
noise~\cite{Bittner2024PhilMag}; the double-quantum linewidth measures that
protection directly.

\subsection{The double-quantum experiment}

Three pulses with wave vectors $\mathbf k_1$, $\mathbf k_2$, $\mathbf k_3$,
and detection along $\mathbf k_s=\mathbf k_1+\mathbf k_2-\mathbf k_3$,
isolate the pathways in which the first two pulses each add one quantum, so
that the system evolves as $|f\rangle\langle g|$ during
$t_2$~\cite{Kim2009DQC,StoneNelson2009,KochSilva2025}
[Fig.~\ref{fig:model}(b)]. Fourier transforming all three intervals gives
the third-order two-quantum response, which is non-rephasing: the
coherences in $t_1$ and $t_3$ evolve with the same sign of phase,
\begin{align}
S_{\rm DQC}(\omega_3,\Omega_2,\omega_1)={}&\sum_p
\operatorname{Tr}\!\bigl[\mu\,\mathcal G(\omega_3)\,\mathcal V_3^{(p)}
\mathcal G(\Omega_2)\nonumber\\
&\times\mathcal V_2^{(p)}\mathcal G(\omega_1)\,
\mathcal V_1^{(p)}\rho_0\bigr],
\label{eq:dqc}
\end{align}
where $\mathcal G(\omega)=-(\Liouvillian+i\omega)^{-1}$, $\rho_0=|g\rangle\langle g|$,
and $\mathcal V_j^{(p)}$ applies the dipole of pulse $j$ to the ket or the
bra, as phase matching allows in pathway $p$~\cite{Mukamel1995}. Because
$|f\rangle\langle g|$ is an eigenvector of $\Liouvillian$ with eigenvalue
$-i\omega_f-\Gamma_{2Q}$, where $\omega_f$ is the biexciton frequency, the
middle resolvent acts on it as a number:
\begin{equation}
S_{\rm DQC}(\omega_3,\Omega_2,\omega_1)
=\frac{A(\omega_3,\omega_1)}{\Gamma_{2Q}-i(\Omega_2-\omega_f)},
\label{eq:dqc-pole}
\end{equation}
with
\begin{align}
A(\omega_3,\omega_1)={}&\sum_p
\operatorname{Tr}\!\bigl[\mu\,\mathcal G(\omega_3)\,\mathcal V_3^{(p)}
|f\rangle\langle g|\bigr]\nonumber\\
&\times\langle f|\,\mathcal V_2^{(p)}\mathcal G(\omega_1)\,
\mathcal V_1^{(p)}\rho_0\,|g\rangle.
\label{eq:dqc-A}
\end{align}
The second factor is the amplitude for the first two pulses to create
$|f\rangle\langle g|$ through a single-quantum coherence, resonant at the
exciton frequencies $\omega_\pm$; the first is the amplitude for
$|f\rangle\langle g|$ to radiate after pulse 3, resonant at $\omega_\pm$ and
$\omega_f-\omega_\pm$. Neither depends on $\Omega_2$, and only $A$ carries
the single-quantum widths $\Gamma_\pm$. Nor does $A$ depend on $K_{12}$:
every coherence in $t_1$ and $t_3$, $|e\rangle\langle g|$ or
$|f\rangle\langle e|$, differs between ket and bra in one site occupation,
so the correlation enters $S_{\rm DQC}$ only through the pole. Every cut
along $\Omega_2$ is therefore the same Lorentzian, centered at the biexciton
frequency with half-width $\Gamma_{2Q}$, whatever $\omega_1$, $\omega_3$,
and the packing [Fig.~\ref{fig:model}(c--f)].
To test this, we performed
numerical checks on the full maps of Fig.~\ref{fig:model}(c--e) to confirm
both statements to a relative error of $2\times10^{-14}$ (supplementary
material, Sec.~S1).

\section{The DQC sum rule}
\label{sec:sumrule}

\subsection{Derivation}

The double-quantum width alone fixes only $\gamma(1+\xi)$, and relaxation,
transfer, and excitonic mixing broaden every line. A sum rule isolates these
contributions.

First, we note that
every jump operator in Eq.~\eqref{eq:L} annihilates the ground state:
$n_i|00\rangle=s_i|00\rangle=T_{ij}|00\rangle=0$. For a coherence
$\rho=|a\rangle\langle00|$ and any such operator $C$, both $C\rho C^\dagger$
and $\rho C^\dagger C$ vanish, and $[n_i,[n_j,\rho]]=n_in_j\rho$. Hence
\begin{equation}
\Liouvillian\bigl(|a\rangle\langle00|\bigr)
=-i\bigl(H_{\rm eff}|a\rangle\bigr)\langle00|,
\qquad
H_{\rm eff}=H-\frac{i}{2}M,
\label{eq:heff}
\end{equation}
with
\begin{equation}
M=\sum_{ij}K_{ij}n_in_j+\sum_ir_i\,s_i^\dagger s_i
+\sum_{i\neq j}k_{i\to j}T_{ij}^\dagger T_{ij}.
\label{eq:M}
\end{equation}
Consequentty, coherences with the ground state evolve under a non-Hermitian
Hamiltonian acting on the ket alone. Both $H$ and $M$ conserve excitation
number, so the single-quantum coherences and the double-quantum coherence
each span an invariant block of the full $\Liouvillian$, and the eigenvalues of
$H_{\rm eff}$ in each block set the homogeneous linewidths. Decay of the
biexciton feeds the single-quantum block, but nothing flows back to the two-quantum state;
$\Liouvillian$ is block triangular, and the eigenvalues are unchanged.

In the one-exciton basis $\{|10\rangle,|01\rangle\}$,
\begin{align}
H_{\rm eff}^{(1)}={}&
\begin{pmatrix}\epsilon_1&J_{12}\\ J_{12}&\epsilon_2\end{pmatrix}\nonumber\\
&-\frac{i}{2}\,
\mathrm{diag}\bigl(K_{11}+r_1+k_{1\to2},\;K_{22}+r_2+k_{2\to1}\bigr),
\label{eq:heff1}
\end{align}
which does not contain $K_{12}$. Its eigenvalues are $E_\pm$, and the
eigenmodes $|e_\pm\rangle\langle g|$ decay at
$\Gamma_\pm=-\operatorname{Im}E_\pm$. The Hermitian part has a real trace, so
\begin{equation}
\Gamma_++\Gamma_-
=\tfrac12\left(K_{11}+K_{22}+r_1+r_2+k_{1\to2}+k_{2\to1}\right)
\label{eq:sqsum}
\end{equation}
for any $\epsilon_1$, $\epsilon_2$, and $J_{12}$. Coupling redistributes
damping between the modes but cannot change the sum. The biexciton
$|11\rangle$ is an eigenstate of $H$, with
$n_in_j|11\rangle=s_i^\dagger s_i|11\rangle=|11\rangle$ and
$T_{ij}^\dagger T_{ij}|11\rangle=0$, so $|11\rangle\langle00|$ decays at a rate given by
\begin{equation}
\Gamma_{2Q}=\tfrac12\left(K_{11}+K_{22}\right)+K_{12}
+\tfrac12\left(r_1+r_2\right).
\label{eq:dq}
\end{equation}
Exciton transfer does not contribute to this rate since a doubly excited dimer has no empty site to
receive an excitation. Subtracting
the sum of the single-exciton rates from the 
biexciton rate one obtains the sum rule:
\begin{equation}
\boxed{\;\Gamma_{2Q}-(\Gamma_++\Gamma_-)
=K_{12}-\tfrac12\left(k_{1\to2}+k_{2\to1}\right).\;}
\label{eq:sumrule}
\end{equation}
Site energies, $J_{12}$, $\Delta_{\rm B}$, the diagonal covariances, and the
relaxation rates all cancel, for unequal $K_{ii}$ and either sign of
$K_{12}$. Three homogeneous linewidths and the mean transfer rate
$\bar k=\tfrac12(k_{1\to2}+k_{2\to1})$ therefore determine the correlation,
including its sign, without a fit to the exciton Hamiltonian.

\subsection{Numerical test and assumptions}

\begin{figure}[t]
\centering
\includegraphics[width=\columnwidth]{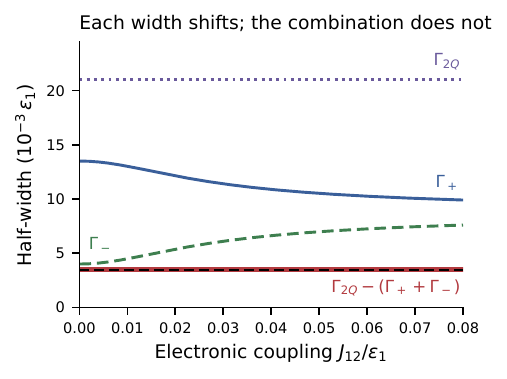}
\caption{Test of Eq.~\eqref{eq:sumrule} against the full $16\times16$
Liouvillian of Eq.~\eqref{eq:L} for a heterodimer as $J_{12}$ increases.
Mixing moves damping between $\Gamma_+$ and $\Gamma_-$, but
$\Gamma_{2Q}-(\Gamma_++\Gamma_-)$ stays on $K_{12}-\bar k$ (dashed).
Parameters: $\epsilon_2=1.04$, $\Delta_{\rm B}=-0.06$, $K_{11}=0.020$,
$K_{22}=0.006$, $\xi=0.5$, $r_1=0.004$, $r_2=0.001$, $k_{1\to2}=0.003$,
$k_{2\to1}=0.001$. Model units, $\epsilon_1=1$.}
\label{fig:sumrule}
\end{figure}

Figure~\ref{fig:sumrule} tests Eq.~\eqref{eq:sumrule} against the full
$16\times16$ Liouvillian of Eq.~\eqref{eq:L} for one heterodimer as $J_{12}$
grows. Coupling shifts $\Gamma_\pm$ by several times $K_{12}$ while the
combination stays fixed. For 300 dimers with every parameter drawn at
random, the two sides differ by at most $4\times10^{-16}$ (Sec.~S2).
Here and below, rates and their errors are in units of $\epsilon_1$; an
error given as a number is an absolute difference, and one given as a
percentage is relative.

Three assumptions enter. First, $\Gamma_\pm$ equal the measured homogeneous
half-widths when the lines are resolved; when they overlap, the sum
$\Gamma_++\Gamma_-$ must come from a fit of the joint line shape. Second,
every jump operator annihilates the ground state and conserves or lowers the
excitation number. This holds for any number of sites, and for vibronic
levels when only the lowest vibrational level of the ground state is
populated. It also requires $|11\rangle$ to be unmixed: charge-transfer
configurations or a double excitation of one chromophore would spread the
double-quantum width over several lines and add their noise to the sum.
Third, the noise is white and acts on the site energies.
Section~\ref{sec:general} relaxes the last assumption in both respects and
adds biexciton annihilation, which the rule must account for when the
biexciton is short-lived.

\subsection{Why the double-quantum line identifies $\xi$}

The dephasing parts of the widths map $(\gamma,\xi)$ triangularly onto
$\Gamma_{2Q}\to\gamma(1+\xi)$ and $\Gamma_++\Gamma_-\to\gamma$. Absorption
fixes only $\gamma$; a DQC spectrum, single-quantum in $t_1$ and $t_3$ and
double-quantum in $t_2$, fixes both. This is why fits to synthetic DQC
spectra with 1\% noise recover $\xi$. We fitted in two ways: by direct
least squares, and by derivative-guided fitting with SAKE-DT (SAKE with Duhamel
transport), a method we developed recently~\cite{BittnerSilvaSAKEDT2026}. SAKE-DT rests on
the Spectral Autodiff Kernel Expansion
(SAKE)~\cite{bittner2026sakespectralautodiffkernel}, which computes
first- to third-order derivatives of the complex nonlinear response with
respect to the model parameters. Automatic differentiation supplies the
derivatives of the Liouvillian, and Duhamel expansions carry them through
the successive optical intervals of each pathway. The resulting local
expansion predicts how each spectral feature changes with each parameter.
SAKE-DT uses it to propose each parameter update and accepts the update
only if the recomputed spectrum fits better. Both routes recover
$\xi=0.60$ and $-0.55$ with relative errors below 0.6\%, and $\xi=0$ with an
absolute error below 0.003, for both H and J dimers (Sec.~S7).
Equation~\eqref{eq:sumrule} gives a model-free check on such a fit.

\section{Generalizations}
\label{sec:general}

\subsection{Aggregates of any size}

Our model and analysis are not limited to a two-site system. For $N$
two-level chromophores, let $\sigma_i^-$ lower site $i$ in every
configuration in which it is excited, and let
$\sigma_i^+=(\sigma_i^-)^\dagger$ and $n_i=\sigma_i^+\sigma_i^-$. The
Hamiltonian
\begin{equation}
H=\sum_i\epsilon_in_i+\sum_{i\neq j}J_{ij}\sigma_i^+\sigma_j^-
+\sum_{i<j}\Delta_{ij}n_in_j
\label{eq:H-N}
\end{equation}
includes a biexciton shift $\Delta_{ij}$ for each pair. Population
relaxation acts through $s_i=\sigma_i^-$ at rates $r_i$, and incoherent hops
act through $T_{i\to j}=\sigma_j^+\sigma_i^-$ at rates $k_{i\to j}$; for
$N=2$ these are the operators of Eq.~\eqref{eq:L}. The dissipative part of
$H_{\rm eff}=H-\tfrac{i}{2}M$ is
\begin{equation}
M=\sum_{ij}K_{ij}n_in_j+\sum_ir_i\,s_i^\dagger s_i
+\sum_{i\neq j}k_{i\to j}T_{i\to j}^\dagger T_{i\to j}.
\label{eq:M-N}
\end{equation}
Both $H$ and $M$ conserve the excitation number, so the coherences of each
excitation manifold with the ground state form an invariant block governed
by $H_{\rm eff}$. On the $N$-dimensional one-exciton block,
$\operatorname{Tr}n_in_j=\delta_{ij}$,
$\operatorname{Tr}s_i^\dagger s_i=1$, and
$\operatorname{Tr}T_{i\to j}^\dagger T_{i\to j}=1$. On the
$\tfrac12N(N-1)$-dimensional two-exciton block,
$\operatorname{Tr}n_in_j$ equals $N-1$ for $i=j$ and 1 for $i\neq j$,
$\operatorname{Tr}s_i^\dagger s_i=N-1$, and
$\operatorname{Tr}T_{i\to j}^\dagger T_{i\to j}=N-2$, because a hop needs an
excited donor and an empty acceptor. The sum of the widths in each block is
$\tfrac12\operatorname{Tr}M$ over that block, so
\begin{align}
\sum_f\Gamma_{2Q,f}-(N-1)\sum_e\Gamma_{1Q,e}
={}&\sum_{i<j}K_{ij}\nonumber\\
&-\tfrac12\sum_{i\neq j}k_{i\to j},
\label{eq:sumrule-N}
\end{align}
where $e$ and $f$ run over all one- and two-exciton eigenmodes and
$\Gamma_{1Q,e}$, $\Gamma_{2Q,f}$ are minus the imaginary parts of the
eigenvalues of $H_{\rm eff}$ in the two blocks. For $N=2$ it reduces to
Eq.~\eqref{eq:sumrule}. Relaxation again cancels. The right-hand side equals
$\tfrac12\bigl(K_{\rm tot}-\sum_iK_{ii}\bigr)$ less transfer, where
$K_{\rm tot}$ is the noise strength of the total transition energy
$\sum_i\delta\epsilon_i$: the linewidths measure how collectively the
environment acts.

Equation~\eqref{eq:sumrule-N} matches the full $4^N\times4^N$ generator for
random trimers and tetramers to within $7\times10^{-15}$ (Sec.~S3).

The rule has a practical cost. It needs the widths of all $N$ one-exciton
and all $\tfrac12N(N-1)$ two-exciton eigenmodes: three two-exciton lines for
a trimer and six for a tetramer. It also needs the widths of dark modes,
which carry little or no oscillator strength. In symmetric aggregates such
as the B850 ring most one-exciton states are dark, so the full sums may be
out of reach. Individual $K_{ij}$ need more information still. When the
couplings are small compared with the site-energy differences, each
two-exciton eigenmode belongs to one pair of sites, and the dimer rule holds
pair by pair,
\begin{equation}
\Gamma_{2Q,ij}-\Gamma_{1Q,i}-\Gamma_{1Q,j}
\simeq K_{ij}-\tfrac12\left(k_{i\to j}+k_{j\to i}\right),
\label{eq:sumrule-pair}
\end{equation}
where $\Gamma_{1Q,i}$ and $\Gamma_{2Q,ij}$ are the widths of the modes
localized on site $i$ and on sites $i$ and $j$. The relation is exact for
$J_{ij}=0$. Mixing adds errors of order $(J_{ij}/\Delta\epsilon)^2$, where
$\Delta\epsilon$ is a typical site-energy difference, and these errors cancel
in the sum of Eq.~\eqref{eq:sumrule-N}. In a test trimer with site-energy
differences of 0.12--0.25, the pairwise error is about 1\% of the largest
$K_{ij}$ for couplings of 0.01 and 16\% for couplings of 0.04 (Sec.~S3).
Beyond weak mixing, separating the $K_{ij}$ requires a model of the exciton
eigenvectors.

\subsection{Fluctuating couplings}

Let the couplings fluctuate as well, $J_{ij}\to J_{ij}+\delta J_{ij}(t)$,
acting through the hopping operators
$V_{ij}=\sigma_i^+\sigma_j^-+\sigma_j^+\sigma_i^-$. Collect all noise
operators, $A=(n_1,\dots,n_N,V_{12},V_{13},\dots)$, with a joint white-noise
covariance $C$, so that the dephasing term is
$-\tfrac12\sum_{ab}C_{ab}[A_a,[A_b,\rho]]$. Every $V_{ij}$ annihilates
$|0\cdots0\rangle$ and conserves excitation number, so the argument of
Sec.~\ref{sec:sumrule} still applies and $M$ gains $\sum_{ab}C_{ab}A_aA_b$.
The traces needed are $\operatorname{Tr}V_{ij}^2=2$ on the one-exciton block
and $2(N-2)$ on the two-exciton block. Products $n_iV_{kl}$ and
$V_{ij}V_{kl}$ with $\{i,j\}\neq\{k,l\}$ have no diagonal elements, so every
cross-covariance drops out. Hence
\begin{align}
\sum_f\Gamma_{2Q,f}-(N-1)\sum_e\Gamma_{1Q,e}
={}&\sum_{i<j}K_{ij}-\tfrac12\sum_{i\neq j}k_{i\to j}\nonumber\\
&-\sum_{i<j}K^J_{ij},
\label{eq:sumrule-J}
\end{align}
with $K^J_{ij}=C_{V_{ij}V_{ij}}$ the strength of $\delta J_{ij}$. For the
dimer, $\Gamma_{2Q}-(\Gamma_++\Gamma_-)=K_{12}-\bar k-K^J$: coupling noise
broadens the single-quantum lines and leaves $|11\rangle\langle00|$, on
which hopping cannot act, untouched. It therefore biases the estimate of
$K_{12}$ downward. For random dimers, trimers, and tetramers with a random
joint covariance, Eq.~\eqref{eq:sumrule-J} matches the full generator to
machine precision (Sec.~S4). In those tests $\sum_{i<j}K^J_{ij}$ reaches
0.17, comparable to the linewidths themselves. A model without coupling
noise therefore holds only when $K^J\ll|K_{12}|$.

\subsection{Biexciton annihilation}
\label{sec:annihilation}

Two excitons on neighboring chromophores can annihilate. Usually they fuse
into a higher excited state of one chromophore, which relaxes to the lowest
exciton, so $|11\rangle$ decays to $|10\rangle$ or $|01\rangle$; a
nonradiative channel can also return it to $|00\rangle$. Each channel acts
through a jump operator $\sqrt{\kappa_c}\,|c\rangle\langle11|$ that
annihilates the ground state and lowers the excitation number, so the
argument of Sec.~\ref{sec:sumrule} still applies. These operators act only
on $|11\rangle$. $M$ therefore gains $\kappa_{\rm A}|11\rangle\langle11|$,
where $\kappa_{\rm A}=\sum_c\kappa_c$ is the total annihilation rate, and
nothing in the one-exciton block: annihilation broadens the double-quantum
line by $\tfrac12\kappa_{\rm A}$ and leaves $\Gamma_\pm$ unchanged. Hence
\begin{equation}
\Gamma_{2Q}-(\Gamma_++\Gamma_-)=K_{12}-\bar k+\tfrac12\kappa_{\rm A},
\label{eq:sumrule-XX}
\end{equation}
whichever channel the biexciton takes. Population relaxation broadens both
kinds of line and cancels; annihilation broadens only one and biases the
estimate of $K_{12}$ upward. Equation~\eqref{eq:sumrule} therefore holds as
written when the biexciton lives long compared with its dephasing time,
more precisely when $\tfrac12\kappa_{\rm A}\ll|K_{12}|$. Otherwise the
correction can be measured. The biexciton population decays at
$1/\tau_{XX}=r_1+r_2+\kappa_{\rm A}$, so the biexciton lifetime and the two
exciton lifetimes give $\kappa_{\rm A}=1/\tau_{XX}-(r_1+r_2)$. For $N$
sites, the right-hand side of Eq.~\eqref{eq:sumrule-N} gains
$\tfrac12\sum_{i<j}\kappa_{{\rm A},ij}$, where $\kappa_{{\rm A},ij}$ is the
total annihilation rate of the configuration with sites $i$ and $j$ excited.
For random dimers, trimers, and tetramers with every annihilation channel
open, Eq.~\eqref{eq:sumrule-XX} and its $N$-site form match the full
generator to machine precision (Sec.~S4). In those tests the annihilation
term reaches 0.27, comparable to the linewidths themselves; a model without
annihilation would assign it to $K_{12}$.

\subsection{Line shapes with bath memory}

With memory, a coherence between site configurations without coupling or
relaxation decays as $\exp[-\sum_{ij}\Delta n_i\Delta n_j\,g_{ij}(t)]$, where
\begin{equation}
g_{ij}(t)=\int_0^t(t-s)\,C_{ij}(s)\,ds
\label{eq:g}
\end{equation}
are Kubo's line-shape functions~\cite{Kubo_1962,Kubo_1969}. For white noise,
$g_{ij}=\tfrac12K_{ij}t$. For correlated Ornstein--Uhlenbeck processes,
$C_{ij}(t)=\kappa_i\kappa_jc_{ij}e^{-|t|/\tau_c}$, with root-mean-square
amplitudes $\kappa_i$, correlation time $\tau_c$, $c_{ii}=1$, and
$c_{12}=\xi$,
\begin{equation}
g_{ij}(t)
=\kappa_i\kappa_jc_{ij}\tau_c^2\left(e^{-t/\tau_c}+\frac{t}{\tau_c}-1\right),
\end{equation}
which approaches $\tfrac12K_{ij}t$, with $K_{ij}=2\kappa_i\kappa_jc_{ij}\tau_c$,
for $t\gg\tau_c$.

The double-quantum coherence is special. Because $|11\rangle$ is an
eigenstate of $H$, $J_{12}$ does not mix it, and relaxation and transfer act
on it only through the factor $e^{-(r_1+r_2)t/2}$. It therefore decays as
$\exp[-g_{11}(t)-g_{22}(t)-2g_{12}(t)-\tfrac12(r_1+r_2)t]$ at any coupling
and any correlation time. When bath memory across the pulse boundaries can
be neglected, the double-quantum line along $\Omega_2$ is the Fourier
transform of this function. When $\tau_c$ is short compared with
$1/\Gamma_{2Q}$, the line is Lorentzian with the white-noise width. When
$\tau_c$ is long, it becomes nearly Gaussian, with variance
$\kappa_1^2+\kappa_2^2+2\kappa_1\kappa_2\xi$. Either way, $g_{12}$ enters
the double-quantum line shape exactly. The single-quantum lines have no
such closed form, because $J_{12}$ mixes the two one-exciton states;
Sec.~\ref{sec:redfield} treats them to second order.

In the static limit, with Gaussian site energies of standard deviations
$\sigma_i$ and correlation $c$, the double-quantum frequency
$\epsilon_1+\epsilon_2+\Delta_{\rm B}$ has variance
$\sigma_1^2+\sigma_2^2+2c\,\sigma_1\sigma_2$ exactly, because $|11\rangle$
is unmixed. When $|J_{12}|\ll|\epsilon_2-\epsilon_1|$, each one-exciton line
follows one site, with variance $\sigma_i^2$ up to corrections of order
$(J_{12}/\Delta\epsilon)^2$. The inhomogeneous variances of the three lines
then give $c$. Mixing correlates the one-exciton energies even for $c=0$, as
in delocalized rings~\cite{CaycedoSoler2018}, so this route requires weak
mixing; the double-quantum variance alone stays exact.

\subsection{Sum rule with bath memory: Redfield theory}
\label{sec:redfield}

To second order in the noise, without a secular approximation, the
Bloch--Redfield equation for the dimer reads
\begin{equation}
\dot\rho=-i[H,\rho]-\sum_{ij}\bigl[n_i,\Lambda_{ij}\rho-\rho\Lambda_{ij}^\dagger\bigr],
\label{eq:redfield}
\end{equation}
with
\begin{equation}
\Lambda_{ij}=\int_0^\infty C_{ij}(\tau)\,e^{-iH\tau}n_je^{iH\tau}\,d\tau .
\label{eq:Lambda}
\end{equation}
For white noise, $C_{ij}(\tau)=K_{ij}\delta(\tau)$, so
$\Lambda_{ij}=\tfrac12K_{ij}n_j$ and Eq.~\eqref{eq:redfield} reduces to the
dephasing term of Eq.~\eqref{eq:L}. The relaxation and transfer dissipators
add unchanged.

Let $\rho=|a\rangle\langle00|$. Because $n_i|00\rangle=0$ and $H$ conserves
excitation number, $\Lambda_{ij}|00\rangle=0$. Hence $\rho n_i=0$ and
$\rho\Lambda_{ij}^\dagger=0$, and
\begin{equation}
\dot\rho=-i\bigl(H^{\rm R}_{\rm eff}|a\rangle\bigr)\langle00|,
\label{eq:heff-redfield}
\end{equation}
with
\begin{equation}
H^{\rm R}_{\rm eff}=H-i\sum_{ij}n_i\Lambda_{ij}.
\end{equation}
Coherences with the ground state again evolve under a non-Hermitian operator
acting on the ket alone, and each excitation block is invariant.

To evaluate the widths, write the one-exciton eigenstates as
\begin{align}
|+\rangle&=\cos\theta\,|10\rangle+\sin\theta\,|01\rangle,\nonumber\\
|-\rangle&=-\sin\theta\,|10\rangle+\cos\theta\,|01\rangle,
\label{eq:exciton-basis}
\end{align}
so that
\begin{equation}
\sin^22\theta=\left(\frac{2J_{12}}{\omega_{+-}}\right)^2,
\end{equation}
where $\omega_{+-}$ is the exciton splitting. In this basis the occupations
have the matrix elements
\begin{align}
(n_1)_{++}&=(n_2)_{--}=\cos^2\theta,\nonumber\\
(n_1)_{--}&=(n_2)_{++}=\sin^2\theta,\nonumber\\
(n_1)_{+-}&=-(n_2)_{+-}=-\sin\theta\cos\theta,
\label{eq:n-elements}
\end{align}
and, with $\omega_{ab}$ the difference of eigenenergies,
\begin{equation}
(\Lambda_{ij})_{ab}=(n_j)_{ab}\int_0^\infty C_{ij}(\tau)\,e^{-i\omega_{ab}\tau}\,d\tau .
\end{equation}
The real part of this integral is $\tfrac12\bar S_{ij}(\omega_{ab})$, where
\begin{align}
S_{ij}(\omega)&=\int_{-\infty}^{\infty}C_{ij}(t)\,e^{i\omega t}\,dt,\nonumber\\
\bar S(\omega)&=\tfrac12\bigl[S(\omega)+S(-\omega)\bigr]
\label{eq:spectral-density}
\end{align}
are the spectral densities and their symmetrized form; the imaginary part
shifts frequencies only. The trace over the one-exciton block then gives
\begin{align}
\Gamma_++\Gamma_-
&=\tfrac12\sum_{ij}\sum_{a,b=\pm}(n_i)_{ba}(n_j)_{ab}\,\bar S_{ij}(\omega_{ab})\nonumber\\
&=\tfrac12\bigl[S_{11}(0)+S_{22}(0)\bigr]\nonumber\\
&\quad-\tfrac14\sin^22\theta\,\bigl[S_-(0)-\bar S_-(\omega_{+-})\bigr],
\label{eq:sq-redfield}
\end{align}
plus the relaxation and transfer terms, where
\begin{equation}
S_-=S_{11}+S_{22}-2S_{12}
\end{equation}
is the spectral density of the antisymmetric noise
$\delta\epsilon_1-\delta\epsilon_2$. The biexciton is still an eigenstate,
with
\begin{equation}
n_i\Lambda_{ij}|11\rangle=\left[\int_0^\infty C_{ij}(\tau)\,d\tau\right]|11\rangle ,
\end{equation}
so that
\begin{equation}
\Gamma_{2Q}=\tfrac12\bigl[S_{11}(0)+S_{22}(0)\bigr]+S_{12}(0)+\tfrac12(r_1+r_2).
\label{eq:dq-redfield}
\end{equation}
Subtracting Eq.~\eqref{eq:sq-redfield} from Eq.~\eqref{eq:dq-redfield},
\begin{align}
\Gamma_{2Q}-(\Gamma_++\Gamma_-)
&=S_{12}(0)-\bar k\nonumber\\
&\quad+\tfrac14\sin^22\theta\,\bigl[S_-(0)-\bar S_-(\omega_{+-})\bigr].
\label{eq:sumrule-redfield}
\end{align}
The bracket compares the antisymmetric noise
$\delta\epsilon_1-\delta\epsilon_2$ at zero frequency and at the exciton
splitting. It vanishes for white noise and for weak mixing. Because
$\bar S_-(\omega)\ge0$, the correction never exceeds
$\tfrac14\sin^22\theta\,S_-(0)$, and it is nonnegative for any spectrum
that falls off from zero frequency, so the white-noise rule then
overestimates $K_{12}$. The cross spectrum enters $\Gamma_++\Gamma_-$
through $S_{12}(0)-\bar S_{12}(\omega_{+-})$, which is the weak $\xi$
dependence of the single-quantum widths noted by Abramavicius and
Mukamel~\cite{AbramaviciusMukamel2011Correlated}.

For Ornstein--Uhlenbeck correlations,
\begin{align}
C_{ij}(\tau)&=\frac{K_{ij}}{2\tau_c}\,e^{-|\tau|/\tau_c},\nonumber\\
S_{ij}(\omega)&=\frac{K_{ij}}{1+\omega^2\tau_c^2},
\end{align}
and the correction becomes
\begin{equation}
\tfrac14\sin^22\theta\,S_-(0)\,
\frac{(\omega_{+-}\tau_c)^2}{1+(\omega_{+-}\tau_c)^2}.
\label{eq:ou-correction}
\end{equation}
In the benchmark dimer of Sec.~\ref{sec:HJ} at $\omega_{+-}\tau_c=1$ it is
$(0.4$--$1.4)\times10^{-3}$, depending on $\xi$; with $\tau_c$ known,
Eq.~\eqref{eq:sumrule-redfield} removes it. Equation~\eqref{eq:sumrule-redfield}
matches the full non-secular Redfield generator to machine precision for
400 random dimers, whereas the white-noise rule deviates by up to
$3\times10^{-2}$ (Sec.~S5).

\section{H and J aggregates}
\label{sec:HJ}

Packing sets the sign of $J_{12}$. For parallel transition dipoles $\mu$ a
distance $R$ apart, the point-dipole coupling is
$J_{12}=\mu^2(1-3\cos^2\vartheta)/4\pi\varepsilon_0R^3$, where $\vartheta$
is the angle between the dipoles and the line joining
them~\cite{Kasha1963,HestandSpano2018}. Side-by-side stacking,
$\vartheta>54.7^\circ$, gives $J_{12}>0$, an H aggregate with a bright upper
exciton; head-to-tail or strongly slipped stacking, $\vartheta<54.7^\circ$,
gives $J_{12}<0$, a J aggregate with a bright lower exciton. Reversing the
sign of $J_{12}$ is a similarity transformation, $\mathrm{diag}(1,-1)$, on
the one-exciton block, so H and J dimers have identical linewidths; only the
oscillator strength moves.

\begin{figure}[t]
\centering
\includegraphics[width=\columnwidth]{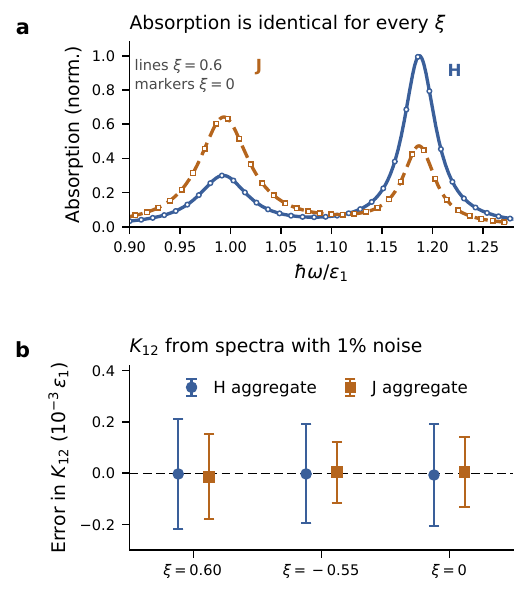}
\caption{H and J dimers ($J_{12}=\pm0.036$, $\gamma=0.026$; other parameters
in Sec.~\ref{sec:HJ}). (a) Absorption for $\xi=0.6$ (lines) and $\xi=0$
(markers). (b) Error in $K_{12}$ from Eq.~\eqref{eq:sumrule} after fitting
200 spectra with 1\% complex noise; bars are one standard deviation
(Table~S1). Model units, $\epsilon_1=1$.}
\label{fig:HJ}
\end{figure}

We use the benchmark dimer of Ref.~\onlinecite{BittnerSilvaSAKEDT2026}:
$\epsilon_2=1.18$, $\Delta_{\rm B}=-0.06$, $J_{12}=\pm0.036$, equal parallel
dipoles, relaxation $r_1=0.03$ and $r_2=0.004$, and detailed-balance
transfer $k_{1\to2}=k\,e^{-\Delta\epsilon/2T}$,
$k_{2\to1}=k\,e^{+\Delta\epsilon/2T}$ with $\Delta\epsilon=\epsilon_2-\epsilon_1$,
$k=0.006$, and $T=0.4$, so $\bar k=0.00615$. Correlated dephasing has
$K=\gamma\begin{pmatrix}1&\xi\\ \xi&1\end{pmatrix}$ with $\gamma=0.026$.
Site 1 relaxes faster, so the lower exciton is broad ($\Gamma_-=0.029981$)
and the upper narrow ($\Gamma_+=0.019172$), and
$\Gamma_{2Q}=0.0586$, $0.0287$, and $0.0430$ for $\xi=0.60$, $-0.55$, and
0, identical for both aggregates. The H aggregate gives the upper exciton
69\% of the oscillator strength; the J aggregate gives the same share to the
lower one. In both, absorption at $\xi=0.6$ and at $\xi=0$ coincide
[Fig.~\ref{fig:HJ}(a)], whereas the double-quantum line tracks $\xi$
identically for both [Fig.~\ref{fig:model}(c--f)].

To see how precisely spectra reveal the correlation, we added 1\% complex
noise to 200 copies each of the linear spectrum and of the double-quantum
line, fitted complex Lorentzian poles (one pole for the double-quantum
line, as Eq.~\eqref{eq:dqc-pole} requires), and applied
Eq.~\eqref{eq:sumrule} with the known $\bar k$ (Sec.~S6). The estimates of
$K_{12}$ are unbiased in every case, including $\xi=0$, where the rule
returns zero within its error [Fig.~\ref{fig:HJ}(b)]. Precision, however,
depends on packing: the standard deviation of $K_{12}$ is
$(1.9$--$2.2)\times10^{-4}$ for H and $(1.2$--$1.7)\times10^{-4}$ for J,
against $|K_{12}|=0.0156$ at $\xi=0.6$. The H aggregate puts only 31\% of
its oscillator strength on the broad lower line, whose width is then
hardest to measure. Packing thus sets how precisely a spectrum reveals the
correlation. The full complex inversion of
Ref.~\onlinecite{BittnerSilvaSAKEDT2026} recovers $\xi$ equally well for
both aggregates (Sec.~S7).

\section{Transfer rate from pump--probe kinetics}
\label{sec:kbar}

An independent estimate of the site-to-site rate, from F\"orster theory or
the temperature dependence of transfer, enters Eq.~\eqref{eq:sumrule}
directly. Alternatively, pump--probe spectroscopy measures the rate
$\lambda$ at which exciton populations equilibrate. This is not $2\bar k$.
In the exciton basis of Sec.~\ref{sec:redfield}, the site hops give secular
rates $k_{-\to+}=k_{1\to2}\sin^4\theta+k_{2\to1}\cos^4\theta$ and
$k_{+\to-}=k_{1\to2}\cos^4\theta+k_{2\to1}\sin^4\theta$, so mixing slows
hopping between excitons. The dephasing term adds
$\sum_{ij}K_{ij}(n_i)_{+-}(n_j)_{-+}=\tfrac14\sin^22\theta\,(K_{11}+K_{22}-2K_{12})$
in each direction: the antisymmetric noise drives transfer of its own. The
equilibration rate is the sum of the forward and backward rates,
\begin{align}
\lambda={}&2\bar k\left(1-\tfrac12\sin^22\theta\right)\nonumber\\
&+\tfrac12\sin^22\theta\,\left(K_{11}+K_{22}-2K_{12}\right),
\label{eq:lambda}
\end{align}
since $\sin^4\theta+\cos^4\theta=1-\tfrac12\sin^22\theta$. Both corrections
vanish without mixing.

Equations~\eqref{eq:sumrule} and \eqref{eq:lambda} are linear in $K_{12}$
and $\bar k$. Equation~\eqref{eq:sqsum} gives
$K_{11}+K_{22}=2(\Gamma_++\Gamma_-)-(r_1+r_2)-2\bar k$, with $r_i$ from the
population lifetimes. Writing $s=\sin^22\theta$ and
$\Sigma=\Gamma_{2Q}-(\Gamma_++\Gamma_-)$,
\begin{equation}
\begin{pmatrix}1&-1\\ -s/2&1-s\end{pmatrix}
\begin{pmatrix}K_{12}\\ \bar k\end{pmatrix}
=\begin{pmatrix}\Sigma\\
\lambda/2-\tfrac{s}{4}\bigl[2(\Gamma_++\Gamma_-)-r_1-r_2\bigr]\end{pmatrix},
\label{eq:joint}
\end{equation}
whose determinant, $1-\tfrac32s$, stays near one for weak mixing. For
parallel dipoles of equal strength, the two absorption peaks have areas in
the ratio $(1+\sin2\theta)/(1-\sin2\theta)$, which fixes $s$.

For the benchmark dimer ($s=0.138$), Eq.~\eqref{eq:lambda} matches the
exact equilibration rate of the full Liouvillian with a relative error
below 0.6\%
(Sec.~S8). Taking $\bar k=\lambda/2$ biases $K_{12}$ upward by up to
$2.3\times10^{-3}$, ten times the scatter from spectral noise, and reports
$\xi\approx0.05$ for an uncorrelated bath; the joint solution removes the
bias to within $7\times10^{-5}$. In measured data, $\lambda$ must be
separated from population decay by a kinetic fit.

\section{Measured lines}
\label{sec:measured}

Static disorder broadens every line, and correlated static disorder could
mimic a dynamic correlation, so Eq.~\eqref{eq:sumrule} must use homogeneous
widths. Rephasing one-quantum two-dimensional spectra separate these for the
single-quantum lines. Equation~\eqref{eq:dqc} is non-rephasing, so with
disorder its $\Omega_2$ width bounds $\Gamma_{2Q}$ only from above;
fifth-order two-quantum rephasing spectroscopy separates the homogeneous
$\Gamma_{2Q}$~\cite{Turner2011}. Exciton--exciton scattering broadens
two-exciton coherences in a density-dependent way: in GaAs quantum wells,
the homogeneous width of the unbound two-exciton coherence depends on laser
fluence~\cite{Turner2011}. Extrapolation to zero fluence removes this
contribution. Entangled photon pairs offer another route: they excite the
double-quantum coherence through two correlated photons at very low
flux~\cite{Bittner2020Entangled,Dambal2025Lyapunov}, so a biphoton
measurement of $\Gamma_{2Q}$ would avoid excitation-induced broadening.
Vibronic structure adds lines and pathways that a two-level-per-site model
omits; the effective-Hamiltonian argument still applies, but more lines
enter the sums.

Where should the double-quantum line be sampled? For an isolated,
area-normalized absorptive line with $\alpha=1+\xi$ and
$u=(\Omega_2-\omega_f)/\gamma$,
\begin{equation}
r(u)=\frac{\alpha}{\pi(u^2+\alpha^2)},\qquad
|\partial_\xi r(u)|^2=\frac{(u^2-\alpha^2)^2}{\pi^2(u^2+\alpha^2)^4}.
\end{equation}
The sensitivity to $\xi$ is largest at line center and vanishes one
half-width away.

\section{Implications}
\label{sec:implications}

The sum rule changes what linewidths can tell us in six ways.

\textit{A violation names the missing physics.} The sum rule is a statement
about a class of models, not a law of nature. The Thomas--Reiche--Kuhn
rule~\cite{Thomas1925,ReicheThomas1925,Kuhn1925} works the same way: when
computed oscillator strengths fail to sum to the electron count, the basis
is truncated or the potential depends on velocity. Here each mechanism
outside the starting model moves $\Gamma_{2Q}-(\Gamma_++\Gamma_-)-K_{12}+\bar k$
away from zero in a known direction. Coupling noise lowers it, by $K^J$
[Eq.~\eqref{eq:sumrule-J}]; annihilation raises it, by
$\tfrac12\kappa_{\rm A}$ [Eq.~\eqref{eq:sumrule-XX}]; bath memory raises it
by at most $\tfrac14\sin^22\theta\,S_-(0)$
[Eq.~\eqref{eq:sumrule-redfield}]; and a mixed biexciton splits the
double-quantum line. Measured against an independent estimate of $K_{12}$,
such as one from molecular dynamics of the bath, the sign and size of a
discrepancy
therefore point to the mechanism the model lacks, and a measurement of
$\tau_{XX}$ tests the attribution.

\textit{A witness that needs no transfer rate.} Because $\bar k\ge0$,
Eq.~\eqref{eq:sumrule} bounds the correlation from below:
$K_{12}\ge\Gamma_{2Q}-(\Gamma_++\Gamma_-)$. A double-quantum line broader
than the two single-quantum lines together therefore certifies positively
correlated noise, whatever the transfer rate, the exciton Hamiltonian, the
relaxation, or fluctuations of the coupling, which lower the combination
[Eq.~\eqref{eq:sumrule-J}]. Bath memory can raise it, but only by a bounded
amount: by Eq.~\eqref{eq:sumrule-redfield} the memory term lies between 0
and $\tfrac14\sin^22\theta\,S_-(0)$. A combination larger than this margin
therefore certifies $S_{12}(0)>0$ at any correlation time. The margin is
small when mixing is weak. In the benchmark dimer it is
$\tfrac12\sin^22\theta\,\gamma(1-\xi)$, which is $7\times10^{-4}$ at
$\xi=0.6$, against $K_{12}=1.56\times10^{-2}$, and at most
$3.6\times10^{-3}$ for any $\xi$. Biexciton annihilation also raises the
combination, by $\tfrac12\kappa_{\rm A}$ [Eq.~\eqref{eq:sumrule-XX}], so the
margin must include it when the biexciton is short-lived; the biexciton
lifetime measures it. Anticorrelation needs more: an upper bound on $\bar k$. The test is sharp against the simulations of
Refs.~\onlinecite{OlbrichKleinekathofer2010,Olbrich2011}: if each pigment
has its own bath, the combination equals $-\bar k$, up to the memory term,
and cannot exceed the margin.

\textit{The hidden zero-quantum rate.} The optical zero-quantum width
cannot be measured cleanly, but Eqs.~\eqref{eq:sqsum} and
\eqref{eq:sumrule} fix its dephasing rate anyway:
\begin{align}
\gamma_{\rm ZQ}&\equiv\tfrac12(K_{11}+K_{22})-K_{12}\nonumber\\
&=2(\Gamma_++\Gamma_-)-\Gamma_{2Q}-\tfrac12(r_1+r_2)-2\bar k.
\label{eq:gzq}
\end{align}
(We checked this identity to $6\times10^{-16}$; Sec.~S9. With annihilation,
add $\tfrac12\kappa_{\rm A}$ to the right-hand side.) $\gamma_{\rm ZQ}$
is the rate at which noise destroys a
coherence between the two singly excited sites, the quantity at the center
of the FMO debate. Mixing partly shields the excitonic beat. In the secular
limit the exciton coherence $|+\rangle\langle-|$ dephases at
$\tfrac12\sum_{ij}K_{ij}[(n_i)_{++}-(n_i)_{--}][(n_j)_{++}-(n_j)_{--}]
=\cos^22\theta\,\gamma_{\rm ZQ}$ plus half the total population decay rate
out of the two excitons, which is nonnegative. The beat therefore dephases
at no less than $\cos^22\theta\,\gamma_{\rm ZQ}$ in that limit. We have no
proof beyond it, but non-secular coupling never lowered the beat rate below
this bound in 400 random dimers (Sec.~S9). A waiting-time beat that
outlives $1/(\cos^22\theta\,\gamma_{\rm ZQ})$ is therefore unlikely to be
purely electronic. Linewidths, a transfer rate, and population lifetimes thus
test whether a beat can be electronic, independent of any vibronic
model~\cite{Christensson2012,Tiwari2013,Chin2013}.

\textit{Collective protection.} The right-hand side of
Eq.~\eqref{eq:sumrule-N} fixes $K_{\rm tot}$, and $K_{\rm tot}$ decides
whether exchange narrowing works. A state spread evenly over $N$ sites
samples the mean site energy, whose noise strength is $K_{\rm tot}/N^2$:
$\bar K/N$ for independent baths with mean strength $\bar K$, but $\bar K$
for a fully shared one. Linewidth sums therefore show whether
delocalization protects the bright state of a J aggregate or a
light-harvesting ring, without a model of its excitons.

\textit{Existing spectra.} Electronic DQC spectra already exist for
molecular dimers, semiconductor quantum wells, and
LH2~\cite{Kim2009DQC,Nemeth2010,Turner2011,Karki2019BeforeForster}. Where a
data set resolves the double-quantum line along $\Omega_2$ and the
homogeneous single-quantum widths, Eq.~\eqref{eq:sumrule} applies to it
directly. Where static disorder dominates, the static limit of
Sec.~\ref{sec:general} applies instead: for weakly mixed sites the
inhomogeneous variance of the double-quantum line,
$\sigma_1^2+\sigma_2^2+2c\,\sigma_1\sigma_2$, together with the
single-quantum variances $\sigma_i^2$, gives the correlation $c$ of the
static site energies. Static and dynamic correlation can then be compared in
the same sample.

\textit{Beyond molecules.} Nothing in the derivation is molecular. Any pair
of two-level systems whose noise and dissipation leave the ground state
alone obeys Eq.~\eqref{eq:sumrule}. Correlated dephasing has been measured in
superconducting qubits that share a noise source~\cite{vonLupke2020} and in
silicon spin qubits~\cite{Yoneda2023}, and it sets how well decoherence-free
subspaces protect~\cite{ZanardiRasetti1997,LidarChuangWhaley1998}. Protocols
that compare a single-excitation coherence with single-qubit coherences
assume that the qubits do not exchange energy. The sum rule drops that
assumption: the decay of the $|00\rangle$--$|11\rangle$ coherence and of the
two single-excitation eigenmodes fixes $K_{12}$ at any exchange coupling and
detuning, and $T_1$ cancels.

\section{Conclusions}
\label{sec:conclusions}

Correlated noise is invisible to linear absorption, yet it sets the
double-quantum linewidth. An exact sum rule isolates the noise
cross-covariance from three homogeneous linewidths and a transfer rate,
independent of the exciton Hamiltonian and of relaxation. It rests on one
structural fact: every coherence with the ground state evolves under a
non-Hermitian effective Hamiltonian that conserves excitation number. The
same fact gives the rule for any number of sites, with coupling noise, and,
with a bounded correction, for baths with memory.

Each result holds for the class of generators we assumed: two-level sites
with an unmixed biexciton, and noise and dissipation whose jump operators
annihilate the ground state and conserve or lower the excitation number.
Within that class the sum rule and its $N$-site, coupling-noise, and
annihilation forms are exact. Bath memory enters through Bloch--Redfield theory, at second order in
the noise, where it adds a bounded term. The beat bound is proved in the
secular limit and holds numerically beyond it. Each statement is a testable
bound. As with a no-go theorem, a measured combination that falls outside it
does not refute the rule; it shows which assumption of the model fails. Whether neighboring
chromophores, or neighboring qubits, share their environment thus becomes a
measurement.

\section*{Supplementary Material}

The supplementary material gives the numerical tests of every result: the
double-quantum pole structure (S1), the dimer rule (S2), the $N$-site and
pairwise rules (S3), coupling noise and biexciton annihilation (S4), the Redfield rule (S5), noisy H
and J spectra (S6), the full inversion (S7), the pump--probe transfer rate
(S8), and the zero-quantum rate and beat bound (S9), with a fixed-delay DQC
map (S10) and the scripts, seeds, and expected output behind every number
(S11).

\begin{acknowledgments}
CSA acknowledges funding from the Government of Canada (Canada Excellence
Research Chair CERC-2022-00055), the Institut Courtois, and NSERC (Discovery
Grant RGPIN-2024-05893). ERB acknowledges funding from the National Science
Foundation (CHE-2404788), the Robert A.\ Welch Foundation (E-1337), and the
U.S. Department of Energy, Office of Science (DE-SC0025706), and from IVADO
for a Visiting Professorship at the Institut Courtois.
\end{acknowledgments}

\section*{Author Declarations}

\subsection*{Conflict of Interest}
The authors have no conflicts to disclose.

\subsection*{Author Contributions}
Both authors conceived and developed the analyses, developed the test
models, discussed the results, and wrote and edited the article.

\subsection*{Use of AI tools}
We used Claude (Anthropic; Claude Opus 5.5) to draft and revise text, to
search the literature and check references, to write code for the numerical
tests and for Figs.~\ref{fig:model}(c--f), \ref{fig:sumrule}, and
\ref{fig:HJ} and the supplementary figures, and to check derivations against the
full Liouvillian. The authors conceived the work, directed each step,
verified every derivation, numerical result, and reference, and take full
responsibility for the content.

\section*{Data Availability}

The code that generates every figure and number in this article and its
supplementary material, with expected output, will be deposited at Zenodo on
publication. The inversions of Ref.~\onlinecite{BittnerSilvaSAKEDT2026} use
the public SAKE-DT code (\url{https://github.com/ebitnet65/Duhamel_Transport};
data release \url{https://doi.org/10.5281/zenodo.25068621}).

\bibliographystyle{aipnum4-2}
\bibliography{references,jpclett,prl}

\end{document}